\documentclass[journal]{IEEEtran}
\usepackage{amsmath,amssymb}
\usepackage{graphicx}
\usepackage{booktabs}
\usepackage{cite}
\usepackage{microtype}
\usepackage{url}

\usepackage{graphicx}
\usepackage{tikz}
\usetikzlibrary{positioning,fit,shapes.symbols,arrows.meta,calc}
\tikzset{
  ae block/.style={
    draw, rounded corners=1.5pt, align=center,
    font=\footnotesize, inner xsep=3pt, inner ysep=3pt,
    minimum height=7mm
  },
  ae tx/.style={ae block, draw=blue!55!black, fill=blue!6},
  ae rx/.style={ae block, draw=green!40!black, fill=green!6},
  ae flow/.style={-{Latex[length=1.6mm]}, semithick},
  ae note/.style={font=\footnotesize, inner sep=1pt}
}

\title{Shape-Conditioned Autoencoder for Multiple Nakagami-\(m\) Interference Distributions}

\author{Selma Benouadah and Mojtaba Vaezi%
\thanks{The authors are with Department of Electrical and Computer Engineering, Villanova University, Villanova, PA 19085, USA (e-mail: \{sbenouad, mvaezi\}@villanova.edu). 
This work was supported by the U.S. National Science Foundation under Grant  ECCS-2301778.}
}
\begin{document}
\maketitle

\begin{abstract}
In spectrum-sharing systems, interference with identical average power can exhibit different statistical properties,  requiring different constellation geometries and detection rules. To avoid separate transceiver optimization for each interference condition, we propose a statistically conditioned autoencoder (AE) that jointly learns constellation shaping and nonlinear detection across multiple Nakagami-$m$ interference distributions and multiple interference levels. Providing the shape parameter as input enables interference-dependent constellations and decision regions without retraining. The learned constellations are also evaluated using a Gaussian-phase approximate maximum-likelihood (MLG) detector to distinguish shaping from detection gains. At a signal-to-noise ratio of 30~dB, averaged across the considered configurations, the proposed AE reduces mean symbol error rate by $26\%$ relative to the MLG-optimized benchmark.
\end{abstract}


\section{Introduction}

In spectrum sharing and communication--radar coexistence, interference power alone does not fully characterize symbol detection reliability \cite{Nartasilpa2018,Yacoub2010}. Nonuniform interference phase distributions introduce direction-dependent symbol confusion, such that equidistant symbols may exhibit different error probabilities. The Nakagami-$m$ phase--envelope model captures this behavior, as at a fixed average interference power, $m=1$ corresponds to circular Gaussian interference, whereas $m>1$ introduces direction-dependent statistics \cite{Yacoub2010}. Consequently, both constellation shaping and detection should account for the interference distribution.

In \cite{Papadopoulos2026}, an interference-aware detector is derived and the constellation is optimized accordingly. The resulting Gaussian-phase approximate maximum-likelihood (MLG) detector retains the Nakagami envelope while approximating its phase distribution as Gaussian. Detection involves a harmonic expansion with confluent hypergeometric functions that require numerical care at large arguments \cite{DLMF_2}, while constellation design minimizes the estimated symbol error rate (SER) over $2M$ real coordinates. Adapting this design to different interference statistics generally requires additional constellation optimization. We adopt the resulting constellation and detector as the benchmark, without assuming global optimality.

End-to-end communication via autoencoders (AEs) offer an alternative by jointly learning constellations and detection rules from channel samples \cite{OSheaHoydis2017,Cammerer2020}. Neural receivers and learned communication systems have been investigated under various channel and interference conditions \cite{Honkala2021,Samuel2019,ZhangVaezi2024, 
Chahine2024,VaeziZhang2025,Luostari2025}. However, channel-specific optimization does not establish whether a shared transceiver can retain the benefits of interference-specific design across statistically different disturbance distributions, particularly when both the constellation and decision regions vary.

To address this issue, we propose a shape-conditioned AE trained using the exact Nakagami-$m$ phase--envelope model. Shape conditioning explicitly incorporates $m$ into both the encoder and decoder. For each modulation order $M$ and design signal-to-noise ratio (SNR), a single encoder--decoder pair is trained across $m\in\{1,\ldots,5\}$ and multiple interference levels. The encoder generates a shape-dependent constellation without requiring interference power information, while the decoder uses the received observation, $m$, and the signal and interference powers. This enables statistical adaptation without retraining. In practice, interference parameters may be estimated from pilot or interference-only observations, with the shape index communicated to the transmitter through feedback. We assume these parameters are available and leave estimation errors and signaling overhead for future work.

To isolate shaping and detection gains, the learned constellations are evaluated with both the MLG detector and the neural receiver. {An ablation study is applied to further quantify the contributions of individual AE architectural components, shape conditioning, and training objectives.} At an SNR of 30~dB, averaged over six modulation orders, five interference shapes, and eleven interference levels, constellation shaping alone reduces mean SER by $3\%$, while joint shaping and neural detection achieves an overall reduction of $26\%$ relative to MLG optimization.

\section{System Model and Benchmark Detector}
\label{sec:system}

\subsection{System Model}

We consider the complex baseband channel \cite{Nartasilpa2018, Papadopoulos2026,Yacoub2010}
\begin{equation}
    Y=\sqrt{S}X+A e^{j\Theta}+N, \quad N\sim\mathcal{CN}(0,1)
\end{equation}
where $X\in\mathcal{X}$ is selected from an $M$-ary constellation such as quadrature amplitude modulation (QAM) satisfying $\mathbb{E}[|X|^2]=1$. The interference envelope $A$ follows a Nakagami-$m$ distribution with spread $\Omega=\mathbb{E}[A^2]$, while its phase has density
\begin{equation}
    f_{\Theta}(\theta)
    =
    \frac{|\sin(2\theta)|^{m-1}}
    {2\sqrt{\pi}C(m)},
    \qquad
    C(m)=\frac{\Gamma(m/2)}
    {\Gamma((m+1)/2)},
    \label{eq:phase}
\end{equation}
{where $\Gamma(\cdot)$ denotes the Euler Gamma function.} The variables $X$, $A$, $\Theta$, and $N$ are assumed mutually independent. 
{The signal-to-interference ratio is $\gamma=\frac{S}{\Omega}$ or, equivalently, $\gamma_{\mathrm{dB}}=\mathrm{SNR}-\mathrm{INR}$, where INR is the interference-to-noise ratio. Thus, small $\gamma$ corresponds to an interference-dominated regime,
whereas increasing $\gamma$ indicates that the desired signal becomes
stronger relative to the interference.}

\subsection{MLG Benchmark}
\label{sec:mlg}

The MLG detector \cite{Papadopoulos2026} retains the Nakagami-$m$ envelope and approximates only the interference phase by a moment-matched Gaussian with mean $\pi$ and variance $\sigma_\Theta^2$. 
For each candidate $x_k$, let $r_k e^{j\phi_k}=y-\sqrt{S}x_k$. The detector selects the candidate maximizing
\begin{equation}
 \ell_k^{\rm G}=-r_k^2+
 \log\!\left[I_{0,m}(r_k)+\sum_{h=1}^{K}
 c_h\cos(h\phi_k)I_{h,m}(r_k)\right],
 \label{eq:mlg}
\end{equation}
where $c_h=2(-1)^h e^{-h^2\sigma_\Theta^2/2}$ and
\begin{equation}
    I_{k,m}(r)
    =
    \frac{\Gamma(m+k/2)}
    {2\beta^{m+k/2}k!}
    r^k\,
    {}_1F_1\!\left(
        m+\frac{k}{2};
        k+1;
        \frac{r^2}{\beta}
    \right).
\end{equation}
Here, $I_{k,m}(r)$ is an auxiliary radial term obtained by averaging the likelihood over the Nakagami-$m$ envelope and ${}_1F_1(a;b;z)$ is Kummer's confluent hypergeometric function of the first kind, while $\Gamma(\cdot)$ arises from averaging over the Nakagami envelope. The harmonic weights decay exponentially with $k$, allowing the infinite series to be truncated at a finite $K$ \cite{Papadopoulos2026}.
To avoid overflow in the radial terms, we use Kummer's transformation $e^{-z}{}_1F_1(a;b;z)={}_1F_1(b-a;b;-z)$ \cite{dlmf}, interpolate the scaled radial terms linearly, and check that the logarithm's argument is positive.

\section{Proposed Autoencoder Transceiver}
\label{sec:ae}

\begin{figure}[t]
\centering

\resizebox{\columnwidth}{!}{%
\begin{tikzpicture}[
  x=1mm,y=1mm,
  ae arrow/.style={
    -{Latex[length=1.5mm]},semithick
  },
  ae layer/.style={
    draw,semithick,rounded corners=1.5pt,
    minimum height=12mm,
    inner sep=2pt,
    font=\footnotesize,
    align=center
  },
  ae layer2/.style={
    draw,semithick,rounded corners=1.5pt,
    minimum height=0mm,
    inner sep=2pt,
    font=\footnotesize,
    align=center
  },
  ae tx/.style={
    draw=blue!55!black,fill=blue!9
  },
  ae rx/.style={
    draw=green!40!black,fill=green!9
  },
  ae title/.style={
    anchor=west,font=\small\bfseries,inner sep=0pt
  },
  ae input/.style={
    anchor=east,font=\footnotesize,inner sep=1pt
  },
  ae text/.style={
    font=\small,inner sep=1pt
  }
]


\node[ae title,text=blue!55!black] at (-9,9)
    {(a) Shape-conditioned encoder};


\node[ae layer,ae tx,minimum width=14mm] (eproj) at (19,0)
    {FC(96)\\GELU};

\node[ae layer,ae tx,minimum width=30mm] (eres) at (44,0)
    {\textbf{Residual block $\times3$}\\
     LN, FC(96), GELU\\
     Dropout ($p=0$)};

\node[ae layer,ae tx,minimum width=21mm] (eout) at (75,0)
    {FC(2)\\
     Power norm.\\
     for shape $m$};

\node[ae text] (ex) at (92,0)
    {$\mathbf x_{k,m}$};

\draw[ae arrow] (eproj) -- (eres);
\draw[ae arrow] (eres) -- (eout);
\draw[ae arrow] (eout) -- (ex);

\node[ae input] (ek) at ($(eproj.west)+(-15mm,5mm)$)
    {$k$};
\node[ae layer2,ae tx] (ek_) at ($(eproj.west)+(-7mm,5mm)$)
    {$e_k$};
    
\node[ae input] (bk) at ($(eproj.west)+(-14mm,0mm)$)
    {$\mathbf b_k$};

\node[ae input] (em) at ($(eproj.west)+(-15mm,-5mm)$)
    {$m$};
\node[ae layer2,ae tx] (em_) at ($(eproj.west)+(-7mm,-5mm)$)
    {$e_m$};

\draw[ae arrow] (ek.east) -- (ek_.west);
\draw[ae arrow] (ek_.east) -- ($(eproj.west)+(0,5mm)$);
\draw[ae arrow] (bk.east) -- (eproj.west);
\draw[ae arrow] (em.east) -- (em_.west);
\draw[ae arrow] (em_.east) -- ($(eproj.west)+(0,-5mm)$);

\begin{scope}[yshift=-23mm]

\node[ae title,text=green!35!black] at (-9,9)
    {(b) Neural decoder};


\node[ae layer,ae rx,minimum width=14mm] (dproj) at (19,0)
    {FC(64)\\LN, GELU};

\node[ae layer,ae rx,minimum width=30mm] (dres) at (44,0)
    {\textbf{Residual block $\times3$}\\
     LN, FC(64), GELU\\
     Dropout ($p=0.02$)};

\node[ae layer,ae rx,minimum width=21mm] (dout) at (75,0)
    {FC(M), Softmax\\
     $\arg\max$};

\node[ae text] (dk) at (92,0)
    {$\hat{k}$};

\node[ae input] (yin) at ($(dproj.west)+(-13mm,5mm)$)
    {\small{$\mathbf y/\sqrt S$}};

\node[ae input] (csin) at ($(dproj.west)+(-13mm,1.5mm)$)
    {$c_S$};

\node[ae input] (coin) at ($(dproj.west)+(-13mm,-1.5mm)$)
    {$c_\Omega$};

\node[ae input] (wmin) at ($(dproj.west)+(-13mm,-5mm)$)
    {$\mathbf w_m$};

\draw[ae arrow] (yin.east) -- ($(dproj.west)+(0,5mm)$);
\draw[ae arrow] (csin.east) -- ($(dproj.west)+(0,1.5mm)$);
\draw[ae arrow] (coin.east) -- ($(dproj.west)+(0,-1.5mm)$);
\draw[ae arrow] (wmin.east) -- ($(dproj.west)+(0,-5mm)$);

\draw[ae arrow] (dproj) -- (dres);
\draw[ae arrow] (dres) -- (dout);
\draw[ae arrow] (dout) -- (dk);

\end{scope}

\end{tikzpicture}%
}

\caption{Proposed AE architecture for modulation order $M$.}
\label{fig:ae_arch}
\end{figure}
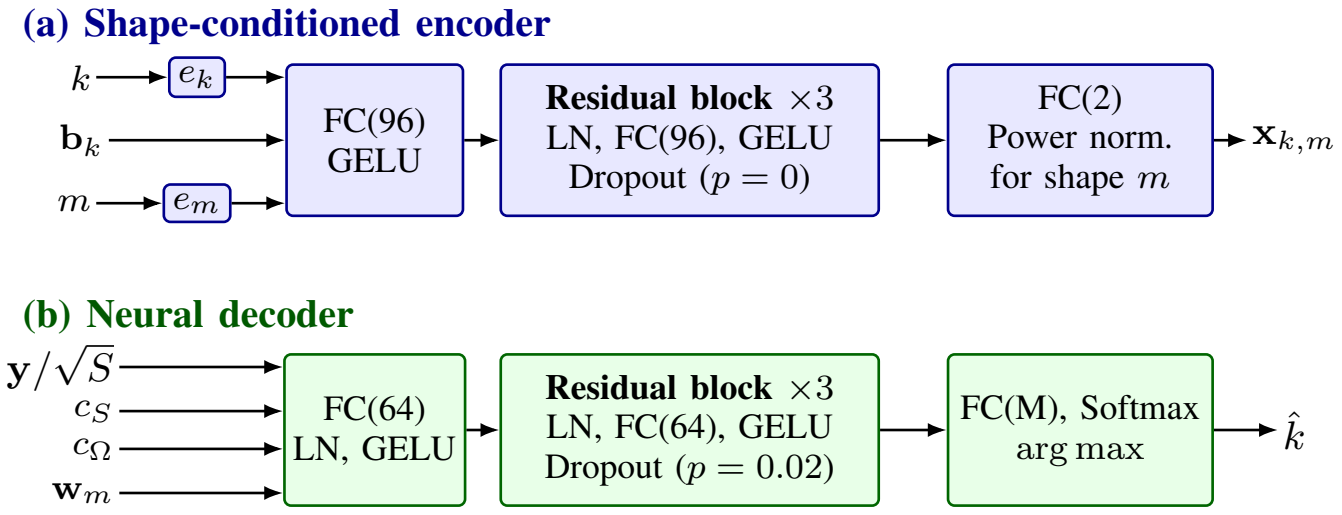

We propose a single AE architecture capable of adapting to multiple interference distributions, considering five Nakagami-$m$ shapes in this work, $m\in\mathcal M=\{1,\ldots,5\}$. The transmitter uses $m$ to adapt the constellation, while the receiver uses $m$ and the signal and interference powers to adapt its decision regions. The network weights are shared across shapes as shown in Fig.~\ref{fig:ae_arch}. The AE needs retraining if the modulation order $M$ or design SNR changes.

{
\subsection{Encoder Architecture}

Let $k\in\{0,\ldots,M-1\}$ denote the transmitted symbol index and $\mathbf b_k\in\{0,1\}^{\log_2M}$ its fixed binary label. The encoder employs two trainable embedding matrices, $\mathbf E_{\rm s}\in\mathbb R^{M\times96}$ and $\mathbf E_{\rm m}\in\mathbb R^{5\times2}$, whose rows define the symbol embedding $\mathbf e_k\in\mathbb R^{96}$ and interference-shape embedding $\mathbf e_m\in\mathbb R^2$, respectively. Both embeddings are learned jointly with the network parameters. The encoder concatenates these embeddings with the bipolar binary label $2\mathbf b_k-\mathbf 1$, where $\mathbf 1$ is the all-ones vector, and maps the resulting input to a two-dimensional in-phase/quadrature (I/Q) point through a width-96 residual network $f_{\boldsymbol\theta}$: $\mathbf x_{k,m} =f_{\boldsymbol\theta} \left(\mathbf e_k,\,2\mathbf b_k-\mathbf 1,\,\mathbf e_m\right)$. The symbol embedding enables individual point adjustment, whereas the shape embedding conditions the entire constellation on the interference distribution. Power normalization is performed separately for each $m$, ensuring equal average transmit energy across all interference shapes.

\subsection{Decoder Architecture}
The decoder receives the I/Q observation $\mathbf y\in\mathbb R^2$, normalized by $\sqrt S$, where $S$ denotes the signal power, together with the normalized operating powers
$c_S=(\mathrm{SNR}_{\rm dB}-20)/20$ and $c_\Omega=(\mathrm{INR}_{\rm dB}-10)/20$, and the
one-hot shape parameter $\mathbf w_m\in\{0,1\}^{5}$, whose $m$th entry is one and all others are zero. The SNR and INR inputs are centered and scaled to maintain comparable feature magnitudes, improve numerical conditioning, and facilitate training across different operating conditions. These nine input features are concatenated and mapped to $M$ real-valued symbol scores by a width-64 residual network $g_{\boldsymbol\phi}$: $\boldsymbol{\ell} =g_{\boldsymbol\phi} \left(\frac{\mathbf y}{\sqrt S},\,c_S,\,c_\Omega,\, \mathbf w_m\right)$, where $\boldsymbol{\ell}\in\mathbb R^M$ contains the symbol logits. Detection is performed as $\hat{k}=\arg\max_{j\in\{0,\ldots,M-1\}}\ell_j$. The normalized observation identifies the received location, while the remaining inputs condition the decision rule on the interference statistics and power. In particular, shape conditioning allows the receiver to adapt its decision regions to the corresponding constellation without retraining. This mapping is learned directly from labeled channel samples, requiring neither explicit constellation coordinates nor candidate-wise distance or likelihood evaluations during detection.
}
\subsection{Training and Loss Function}

Gaussian error linear unit (GELU) \cite{hendrycks2016gaussian} is used as the activation function to provide smooth nonlinear decision regions in the I/Q plane while retaining small positive and negative activations, which is useful for smoothly varying interference-induced decision boundaries. Both networks use three residual blocks with linear normalization (LN), a fully connected layer (FC), GELU, and dropout. Dropout is disabled in the encoder and set to $0.02$ in the decoder during training. LN acts on the features of each observation rather than on batch statistics, so detection does not depend on the composition of the inference.

We train one AE jointly over the five interference shapes in $\mathcal M$ and the interference levels $\mathcal G=\{0,5,10,15,20\}$~dB. Each epoch visits every $(m,\gamma)\in\mathcal M\times\mathcal G$ once in random order, using a fresh minibatch of $B$ channel samples for each pair.
For sample $n$, the encoder maps symbol $k_n$ and shape $m$ to $\mathbf x_{k_n,m}$. Given the resulting observation $\mathbf y_n$ and the channel state, the decoder produces scores $s_{n,1},\ldots,s_{n,M}$. The probability assigned to the transmitted symbol is $\hat p_{n,k_n}
  =\frac{\exp(s_{n,k_n})}{\sum_{j=1}^{M}\exp(s_{n,j})}$.
Let $\mathcal B_{m,\gamma}$ denote the minibatch for operating point $(m,\gamma)$. For each interference shape $m$, the training objective combines the symbol cross-entropy (CE), averaged over the interference levels in $\mathcal G$, with a constellation geometry regularizer:
\begin{align*}
  \mathcal L_m =
  -\mathbb{E}\Big[\frac{1}{|\mathcal G|\log_2 M}
   \sum_{\gamma\in\mathcal G}\,
   \ln\hat p_{n,k_n}\Big]
  +2\times10^{-4}\mathcal R_{\rm geo},
  \label{eq:shape_loss}
\end{align*}
where $\mathcal R_{\rm geo}$, the geometry regularizer, is evaluated separately for each shape as
\begin{align*}
  \mathcal R_{\rm geo}
  &=\mathbb{E}_{i\ne j}\left[
    \exp^{\!\left(-4\|\mathbf x_{i}-\mathbf x_{j}\|^2\right)}\right]
+\frac{0.05}{M}\sum_{i=1}^{M}
    \left(\|\mathbf x_{i}\|^2-1\right)^2.
    \end{align*}
The first term of $\mathcal R_{\rm geo}$ penalizes nearby points within the active constellation. Points from different shapes need not be separated because the receiver knows $m$ and distinguishes only among symbols for that shape. The second term discourages large variations in symbol energy without imposing a constant envelope.
The joint training objective gives equal weight to all considered shapes: $\mathcal L=\frac{1}{5}\sum_{m=1}^{5}\mathcal L_m$.
Each minibatch updates the same AE; the balanced schedule gives each shape and interference level equal representation. 

We use AdamW \cite{Loshchilov2019} which decouples weight decay from adaptive gradient updates, allowing direct regularization of the encoder and decoder parameters despite their different gradient scales and promoting generalization across interference conditions. The weight decay coefficient is set to $10^{-5}$, with initial  learning rates of $10^{-3}$ and $7\times10^{-4}$ for the encoder and decoder, respectively. Both learning rates follow a cosine decay schedule, reaching 12\% of their initial values, with gradient-norm clipping at 5 to improve training stability. We select a single checkpoint using validation SER across all five shapes and use that same checkpoint for every test shape.

\section{Numerical Results}

{We consider two variants of the proposed configuration:
\begin{enumerate}
    \item [\textit{i)}]
 learned neural encoder with MLG detection (AE+MLG),  
\item  [\textit{ii)}] jointly learned neural encoder and decoder (AE+AE),
\end{enumerate}
and compare their performance  against two benchmarks: QAM with MLG detection (QAM+MLG \cite{Papadopoulos2026}) and the MLG-optimized constellation with its associated detector (MLG+MLG \cite{Papadopoulos2026}). Comparing AE+MLG with the benchmarks isolates the contribution of the proposed constellation shaping, while comparing AE+AE with AE+MLG quantifies the additional gain provided by neural detection.}

We test $M\in\{4,8,16,32,64,128\}$, $m\in\{1,\ldots,5\}$, and $\mathrm{SNR}\in\{10,20,30\}$~dB, with $\gamma=\mathrm{SNR}-\mathrm{INR}\in\{0,2,\ldots,20\}$~dB. AE models are trained for 1000 epochs; reported SER is averaged over four independent seeds with $10^6$ test symbols per model. For MLG+MLG, differential evolution searches $2M$ coordinates with approximately $50M$ candidates per generation for up to $\max(100,M)$ generations. Sequential least squares programming (SLSQP) then refines the points for at most $\max(100,M)$ iterations with a finite-difference step of $10^{-2}$. Optimization uses $20{,}000$ common Monte Carlo samples across candidates; validation uses $10^6$ samples. All AE experiments draw training, validation, and test samples from the exact phase law; only the MLG metric approximates the phase as Gaussian. In a separate Gaussian-phase experiment, AE training and testing yielded SER comparable to the exact-phase case, whereas MLG achieved lower SER when its constellation was optimized and evaluated under the approximate law.

\subsection{SER Comparison Across Interference Shapes}
\begin{figure*}[t]
\centering\includegraphics[width=.98\textwidth]{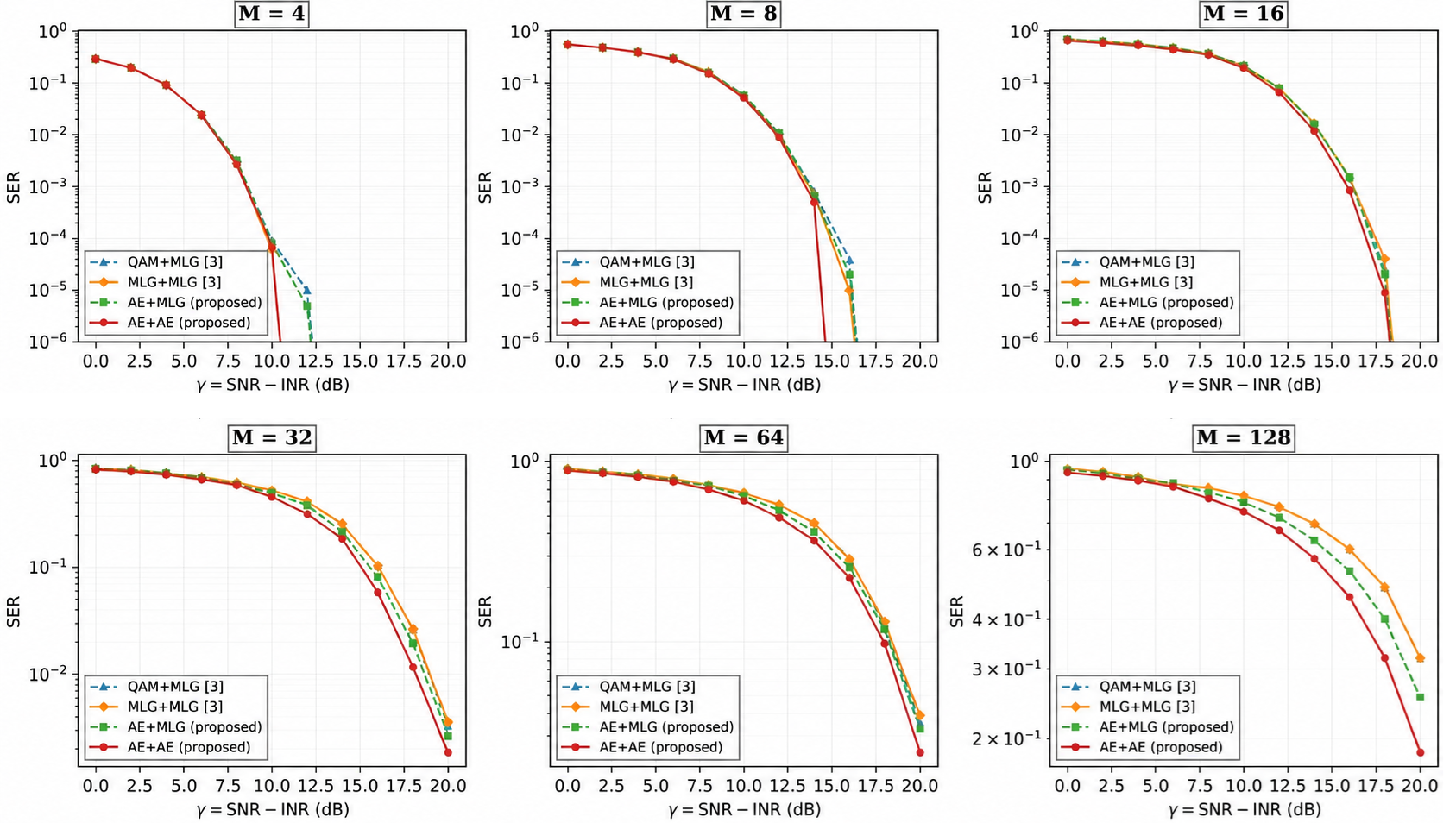}
\caption{SER at $m=2$ and $\mathrm{SNR}=30$ dB for six different modulation orders. AE results are averaged over four independent training seeds.}
\label{fig:sep30}
\end{figure*}

Figure~\ref{fig:sep30} compares the four methods at $m=2$ and $\mathrm{SNR}=30$~dB. Averaged over the 11 tested $\gamma$ values, the full AE reduces mean SER relative to MLG+MLG by only $0.03\%$ and $1.38\%$ for $M=4$ and $8$, respectively. A clearer advantage emerges at $M=16$, where the reduction reaches $7.06\%$, and persists at $M=32$, $64$, and $128$, with reductions of $8.70\%$, $7.60\%$, and $10.50\%$, respectively.
The separation is more pronounced at $\gamma=20$~dB. For $M=32$, $64$, and $128$, the full AE attains relative reductions of $47.8\%$, $37.7\%$, and $42.2\%$, respectively. At the same operating point, AE+MLG yields intermediate SERs of
$2.65\times10^{-3}$, $3.28\times10^{-2}$, and $0.255$. Thus, for all three higher orders, changing the constellation improves detection under the same MLG rule, and changing the receiver on the learned constellation reduces SER further.

Table~\ref{tab:grid} summarizes SER across all modulation schemes and interference levels at $\mathrm{SNR}=30$~dB. The proposed full AE achieves the lowest mean SER for each of the five interference shapes. Overall, replacing the MLG-optimized constellation with the proposed learned constellation reduces mean SER from $0.3839$ to $0.3720$ while retaining the MLG detector. Using the proposed neural detector on the learned constellation reduces mean SER further by a $26.1\%$ reduction relative to MLG+MLG. The relative gain depends on the interference shape: it is smallest at lower shape $m=2$ ($8.0\%$) and largest at $m=5$ ($50.8\%$). This comparison reflects the constellations obtained by numerical optimization, not a global optimal MLG design.

\begin{table}[t]\centering
\caption{Mean SER at 30~dB. Each shape weights the six orders and eleven interference levels equally.}
\label{tab:grid}
\setlength{\tabcolsep}{4pt}
\begin{tabular}{crrrr}\toprule
$m$ & \shortstack{QAM+MLG \cite{Papadopoulos2026}}& \shortstack{MLG+MLG \cite{Papadopoulos2026}}& \shortstack{AE+MLG\\(proposed)} & \shortstack{AE+AE\\(proposed)} \\\midrule
1&0.3260&0.3260&0.3113&\textbf{0.2917}\\
2&0.3833&0.3834&0.3712&\textbf{0.3526}\\
3&0.3992&0.3994&0.3883&\textbf{0.3067}\\
4&0.4047&0.4050&0.3942&\textbf{0.2684}\\
5&0.4053&0.4057&0.3950&\textbf{0.1995}\\\midrule
All&0.3837&0.3839&0.3720&\textbf{0.2838}\\\bottomrule
\end{tabular}\end{table}


\subsection{Constellation Design and Decision Regions}
\begin{figure}[t]
    \centering
    \includegraphics[width=\columnwidth]{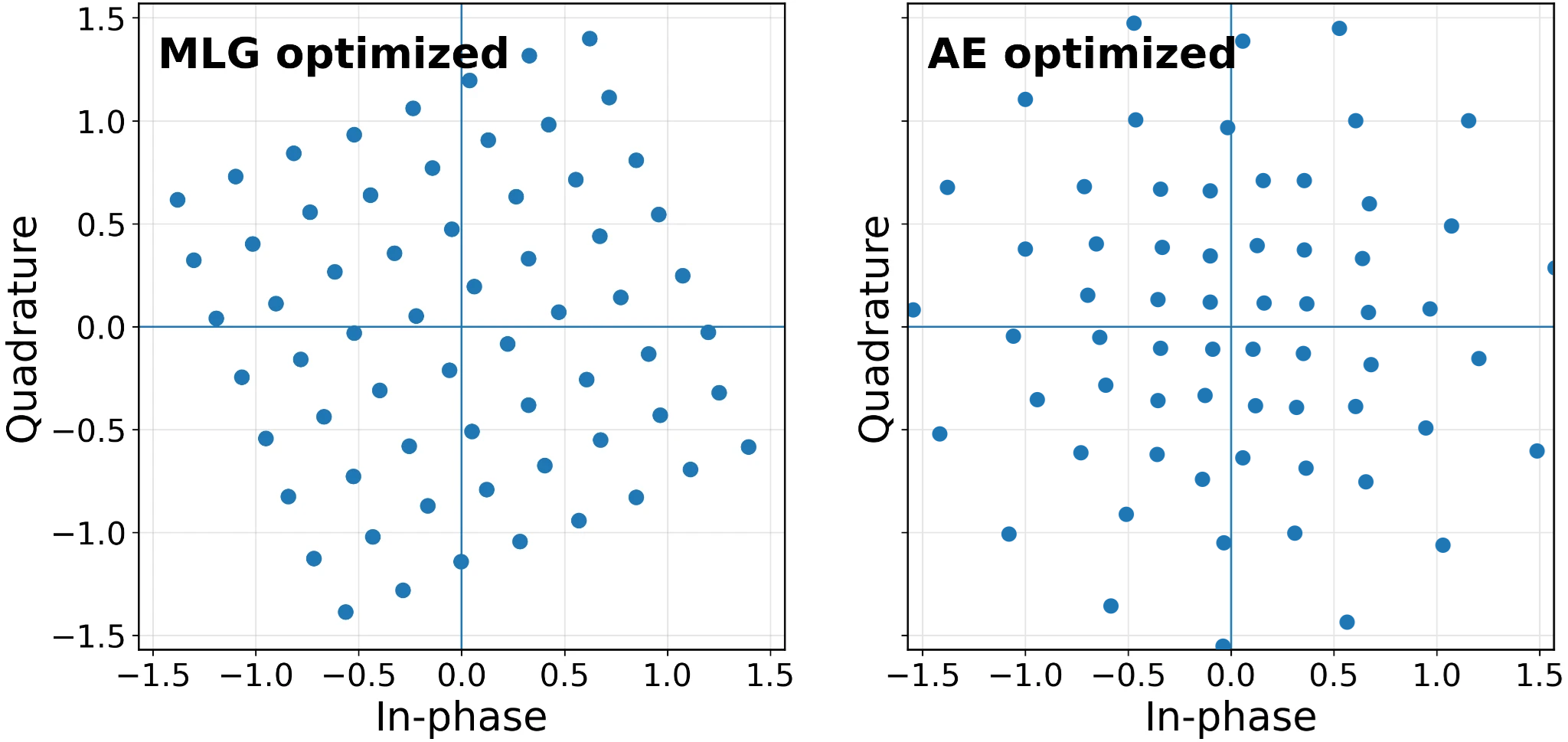}
    \caption{MLG and AE constellations for $M=64$,
    SNR $=30$~dB, and $\gamma=15$~dB.}
    \label{fig:const_compare}
\end{figure}

\begin{figure}[t]
    \centering
    \includegraphics[width=\columnwidth]{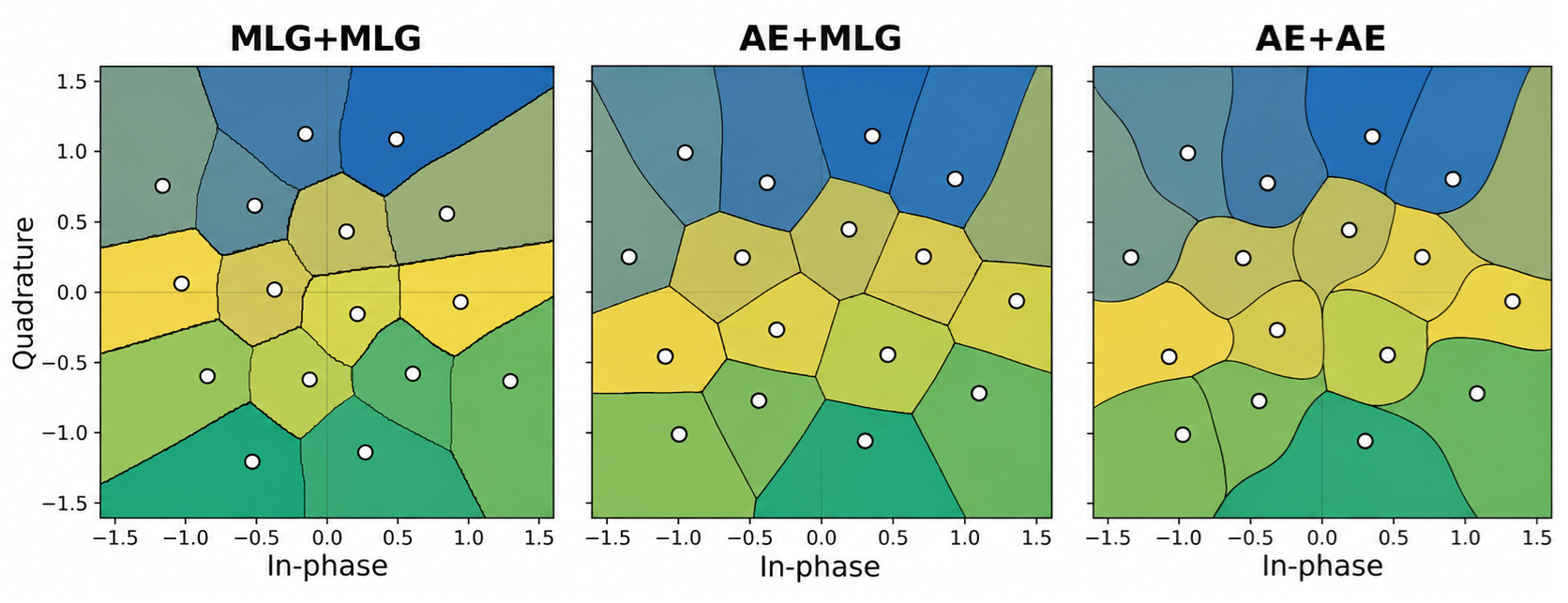}
    \caption{Decision regions at SNR $=20$~dB, INR
    $=10$~dB ($\gamma=10$~dB), and $M=16$. }
    \label{fig:const_DR_compare2}
\end{figure}

\begin{figure}[t]
    \centering
    \includegraphics[width=\columnwidth]{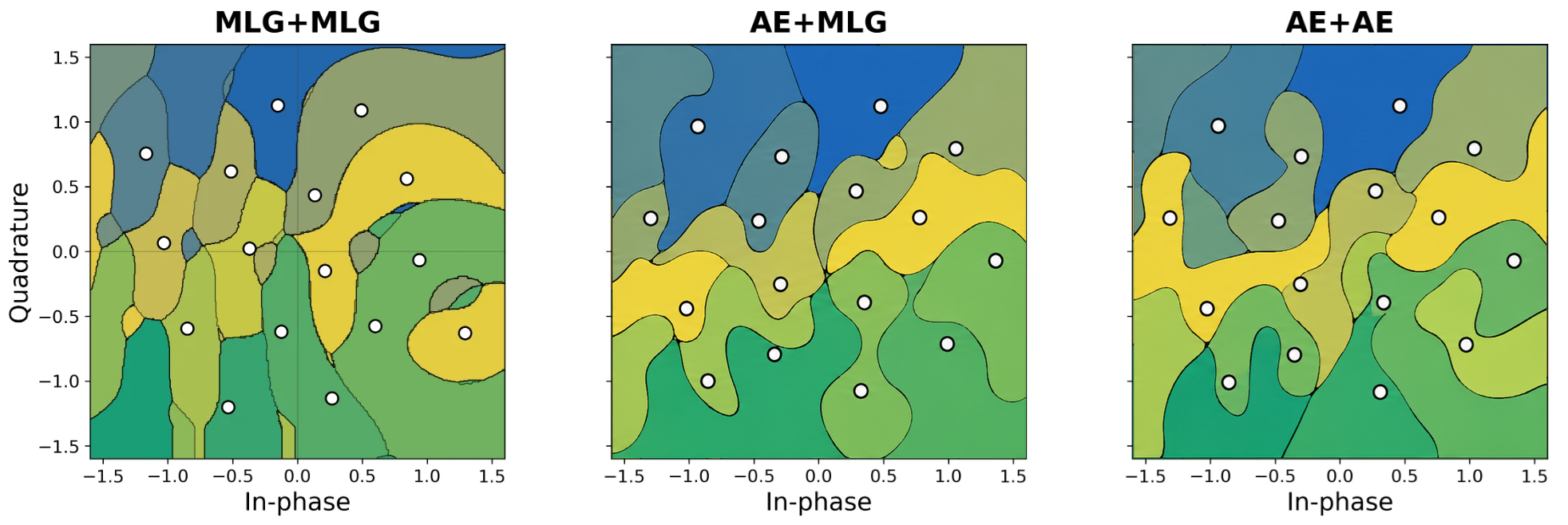}
    \caption{Decision regions at SNR $=20$~dB, INR $=20$~dB
    ($\gamma=0$~dB), and $M=16$.}
    \label{fig:const_DR_compare3}
\end{figure}

\begin{figure}[t]
    \centering
    \includegraphics[width=\columnwidth]{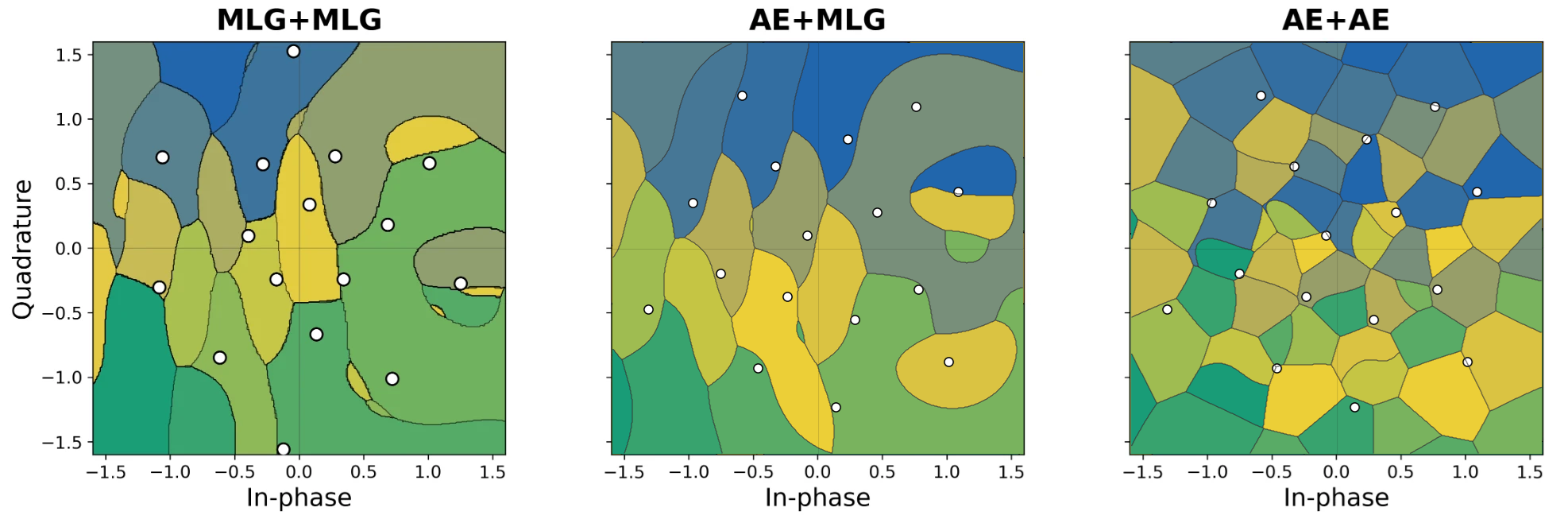}
    \caption{Decision regions at SNR $=10$~dB, INR $=10$~dB
    ($\gamma=0$~dB), and $M=16$.}
    \label{fig:const_DR_compare4}
\end{figure}

At $M=64$, the MLG-optimized constellation retains a layered, QAM-like structure, whereas the AE constellation has more closely spaced interior points and wider gaps near its edges
as illustrated in Fig.~\ref{fig:const_compare}. At $M=16$, Figs.~\ref{fig:const_DR_compare2}--\ref{fig:const_DR_compare4} distinguish the effect of moving the points from that of changing the decision rule. From left to center, the MLG detector is fixed, so the boundaries shift in response to the new constellation.
From center to right, the points are fixed, so differences in the regions show where the two decoders assign the same received sample to different symbols.
At SNR $=20$~dB, increasing the INR from 10 to 20~dB changes the MLG regions from nearly polygonal cells to curved regions with pronounced lobes. As the structured interference becomes stronger, the direction of the residual matters. Curved MLG boundaries also appear in SNR $=10$ INR $=10$~dB, where the signal and interference powers are equal. The neural decoder can reshape the boundaries even in SNR $=20$~dB and INR $=10$~dB,
where the MLG cells remain nearly polygonal. Where AE+MLG and AE+AE achieve similar SER, these boundary differences have little effect on the average accuracy of the symbols, and the learned constellation remains effective under MLG detection.


\subsection{Ablation Study}
\begin{table*}[t]
\centering
\caption{Mean SER across all modulation orders, interference shapes, and levels. Each variant modifies one AE component.}
\label{tab:ablation}
\footnotesize
\setlength{\tabcolsep}{5pt}
\begin{tabular}{@{}lcccccccc@{}}
\toprule
Variant
& \shortstack{Full\\AE}
& \shortstack{BCE instead\\of CE}
& \shortstack{No geometry\\regularization}
& \shortstack{No shape\\input}
& \shortstack{No\\dropout}
& \shortstack{No residual\\connections}
& \shortstack{No\\normalization}
& \shortstack{Batch norm.\\instead of LN} \\
\midrule
Mean SER
& \textbf{0.2838} & 0.2943 & 0.2983 & 0.2992
& 0.3316 & 0.3341 & 0.3643 & 0.4112 \\
\bottomrule
\end{tabular}
\end{table*}
Table~\ref{tab:ablation} reports mean SER over all tests. Replacing layer normalization (LN) with batch normalization raises mean SER by $44.9\%$. A possible explanation is that batch statistics reflect the operating condition of each minibatch, whereas layer normalization scales each example independently.
Removing normalization altogether raises mean SER by $28.4\%$, consistent with the benefit of controlling hidden-feature scales, highlighting their benefit in enabling each block to learn a correction rather than the full mapping. 
Removing dropout increases mean SER by $16.8\%$, suggesting that its regularizing effect helps on fresh channel realizations. Without shape information, mean SER rises by $5.4\%$, indicating that explicit knowledge of $m$ helps constellation adaptation. Omitting geometry regularization costs $5.1\%$, consistent with the benefit of discouraging point crowding and uneven symbol energies. Finally, replacing symbol-wise CE with binary cross-entropy (BCE) raises mean SER by $3.7\%$; symbol-wise CE more directly matches the receiver's $M$-way decision.

\section{Conclusion}
We have proposed a single AE for constellation design under Nakagami-$m$ interference that adapts to five distinct interference shape parameters and varying interference power levels without requiring retraining. Under the conventional MLG detector, the neural encoder reduces mean SER by $3\%$ relative to the MLG-optimized benchmark, while employing the neural decoder yields a further reduction of $23.7\%$. Together, these changes lowered mean SER by $26\%$ relative to MLG optimization with the larger gain attributable to detection. Although the network parameters are shared across interference shapes and levels, a change in modulation order requires retraining. 
These results assume that both transmitter and receiver know $m$; performance with estimated or previously unseen shapes remains open.

\bibliographystyle{IEEEtran}
\bibliography{bib}
\end{document}